\documentclass[aip,jcp,reprint,superscriptaddress,amsmath,amssymb,longbibliography]{revtex4-2}
\usepackage[T1]{fontenc}
\usepackage{lmodern}
\usepackage{graphicx}
\usepackage{booktabs}
\usepackage[hidelinks,unicode]{hyperref}
\usepackage{orcidlink}
\begin{document}
\title{Density interactions suppress phase-sensitive charge spreading in a strongly dimerized SSH chain}
\hypersetup{pdftitle={Density interactions suppress phase-sensitive charge spreading in a strongly dimerized SSH chain},pdfauthor={Yinghao Bai, Boliang Yu, Ruixin Zhou}}
\author{Yinghao Bai}
\affiliation{Zhiyuan College, Shanghai Jiao Tong University, Shanghai 200240, China}
\affiliation{School of Chemistry and Chemical Engineering, Shanghai Jiao Tong University, Shanghai 200240, China}
\author{Boliang Yu\,\orcidlink{0009-0006-4664-5068}}
\email[Corresponding author: ]{yuboliang@sjtu.edu.cn}
\affiliation{School of Physics and Astronomy, Shanghai Jiao Tong University, Shanghai 200240, China}
\author{Ruixin Zhou\,\orcidlink{0009-0004-9303-6674}}
\affiliation{School of Physics and Astronomy, Shanghai Jiao Tong University, Shanghai 200240, China}
\begin{abstract}
In a strongly dimerized Su--Schrieffer--Heeger chain, particles can reach the same final occupations by two orders of hopping. We reverse their relative sign while keeping each hopping magnitude fixed. When the charge on each dimer is held fixed during the time evolution, the two sign choices give identical two-point force correlations. With charge free to move, their spreading differs even after an infinite-temperature average. One hopping order briefly leaves all three dimers singly occupied. For weak hopping \(g\) and intracell repulsion \(V_{\rm in}\), a short-time expansion of the thermal trace gives \(-g^4V_{\rm in}^2t^6/45\) as the leading interaction correction to the spreading of the original chain minus that of the sign-reversed chain. At longer times an orbital projection with diagonal density energies can predict the wrong sign of this difference. Including exchange between orbitals on neighboring dimers recovers the sign found in finite-chain traces. On the infinite chain, bounds at a common resolution in hopping units show that repulsion reduces the magnitude of the filtered current difference by at least 63\% relative to zero repulsion at both hoppings studied. The two signs also give different intercell current responses within the free-chain spectral gap.
\end{abstract}
\maketitle
\pagestyle{plain}\thispagestyle{plain}

\section{Introduction}

A weak bond can carry charge through several sequences of hops. If the particles start and end in the same occupations, the amplitudes for those sequences add before their probability enters a thermal average. Weak-coupling theories often begin with a simpler quantity, the correlation between two rates of charge transfer, or forces, evolved with the weak hopping switched off \cite{ref-1}. Calculations at this order account for much of the current decay in coupled spin chains \cite{ref-2}. Here we ask what such a correlation can tell us about charge spreading when the paths cross neighboring bonds.

The observable matters in a test of path interference. In two-particle quantum walks a change of exchange phase alters the walkers' spatial correlations \cite{ref-3}. Yang et al.~traced a change in spreading after a many-body quench to interference between two hopping sequences that move a hole and a doubly occupied site \cite{ref-4}. In a hard-core anyon chain, Sticlet et al.~found that the infinite-temperature single-particle Green function depends on the statistical phase while the density correlation is independent of it \cite{ref-5}. These examples motivate a direct comparison of two hopping signs in the same thermal charge observable.

For this comparison we use the strongly dimerized Su--Schrieffer--Heeger (SSH) chain \cite{ref-6}. Two sites joined by a strong bond form a dimer. Turning off the weak bonds freezes the charge of each dimer while allowing a particle to move between its sites. Ghosh, Davenport and Schindler described the conserved dimer charges and the orbital dynamics of singly occupied segments in their study of many-body level statistics \cite{ref-7}. We keep the hopping magnitudes and fermionic statistics fixed and change the sign of one process on alternate weak bonds. The process converts two singly occupied dimers into an empty and a doubly occupied dimer, or reverses that change. We call the resulting Hamiltonian the phase probe. Its two-point force correlations in the frozen reference agree with those of the original chain because the two force insertions must undo each other's charge transfer on the same bond.

\begin{figure*}[t]
\centering
\includegraphics[width=.76\textwidth]{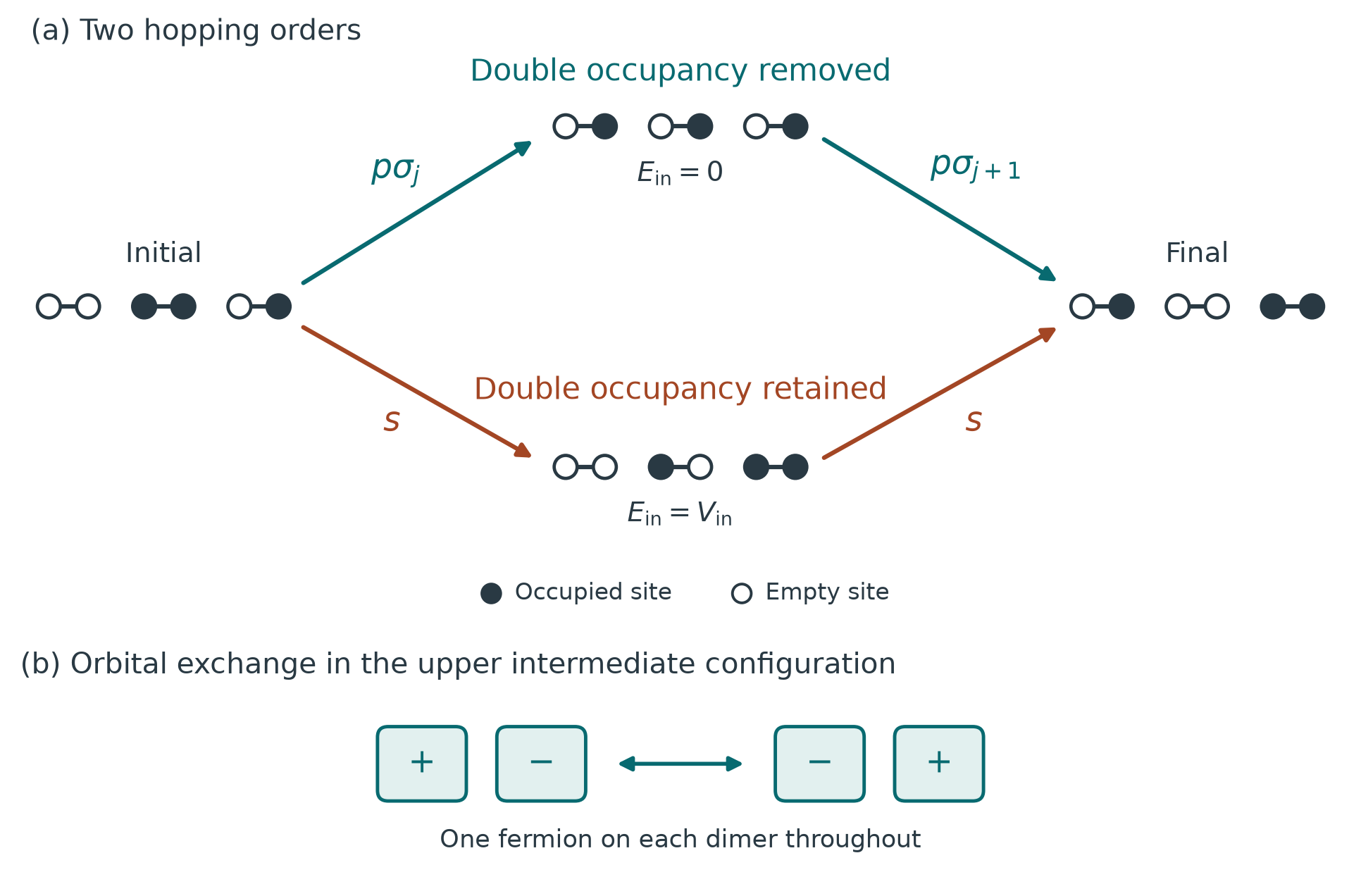}
\caption{(a) Two orders of hopping connect the same initial and final occupations. Joined circles represent the sites of a dimer. The upper route temporarily removes a double occupancy and saves the intracell repulsion energy \(V_{\rm in}\). Each pair conversion on bond \(j\) has amplitude \(p\sigma_j\), where \(p\) is the common conversion amplitude and the bond sign is \(\sigma_j=\pm1\). The lower route retains a double occupancy and has swap amplitude \(s\) at each hop. Alternating the signs of the pair conversions reverses the relative sign of the two routes. (b) The upper intermediate state allows neighboring particles in opposite orbitals to exchange orbital states while each dimer retains one fermion. The labels \(+\) and \(-\) denote symmetric and antisymmetric orbitals. The lower intermediate state has no pair of singly occupied neighbors.}\label{fig:1}
\end{figure*}

Fig.~\ref{fig:1} shows where the difference between the signs enters once the weak bonds are active. Start with an empty dimer next to a doubly occupied dimer and a singly occupied neighbor. Two orders of hopping move the double occupancy onto the neighbor. One passes through a state with three singly occupied dimers. The other retains a doubly occupied dimer along the way. A repulsion within each dimer therefore gives the two intermediate states different energies. The intermediate state with three singly occupied dimers also allows neighboring particles to exchange their orbital states before the next hop.

We measure the spreading of an excess charge initially on one dimer. Its short-time expansion identifies the energy cost that weakens the interference. At longer times we compare complete thermal traces with a slow orbital Hamiltonian, varying its exchange term to see whether internal motion changes which hopping sign spreads the charge farther (Figures 2 and 3). Charge conservation then lets us test for a bulk phase difference through the current between dimers (Fig.~\ref{fig:4}).

\section{Dimer charges and the phase control}

\subsection{Dimer charges and their motion}

Consider \(M\) dimers with \(L=2M\) physical sites. At site \(\alpha=A,B\) of dimer \(r\), \(c_{r,\alpha}\) annihilates a spinless fermion and \(n_{r,\alpha}=c^\dagger_{r,\alpha}c_{r,\alpha}\) counts its occupation. The dimer charge is \(N_r=n_{r,A}+n_{r,B}\). With hoppings \(a\) within dimers and \(g\) between them, and density interactions \(V_{\rm in}\) and \(V_{\rm out}\) on the corresponding bonds, the original SSH Hamiltonian is

\begin{equation}
\begin{aligned}
H_+={}&a\sum_r(c^\dagger_{r,A}c_{r,B}+\mathrm{h.c.})\\
       &+g\sum_r(c^\dagger_{r,B}c_{r+1,A}+\mathrm{h.c.})\\
       &+V_{\rm in}U_{\rm in}+V_{\rm out}U_{\rm out},\\
U_{\rm in}={}&\sum_r n_{r,A}n_{r,B},\\
U_{\rm out}={}&\sum_r n_{r,B}n_{r+1,A}.
\end{aligned}
\end{equation}

We set the mean hopping \((a+g)/2\) to one \cite{ref-7}, with \(\hbar=1\) and unit dimer spacing. Then \(a=2-g\). Halving \(g\) from \(0.10\) to \(0.05\) tests the motion closer to isolated dimers at fixed mean hopping. We vary the two density interactions independently in the short-time expansion. For the finite-chain traces and bulk current calculations we take \(V_{\rm in}=V_{\rm out}=V\). Comparison with \(V=0\) isolates the effect of repulsion. We use \(V=3/8\) as a common interacting benchmark across sizes and hoppings. This puts the repulsion above both weak hoppings and below either strong hopping. Setting the weak hopping to zero at fixed \(a\), \(V_{\rm in}\) and \(V_{\rm out}\) gives the reference Hamiltonian \(H_{\rm ref}\), which conserves every \(N_r\).

A weak hop on bond \(j\) moves one fermion between dimers \(j\) and \(j+1\) and conserves their total charge. If this charge is one or three, the hop swaps the dimer occupations, \(01\leftrightarrow10\) or \(12\leftrightarrow21\). We denote this unit hopping operator by \(T_{s,j}\). If the total charge is two, the hop converts \(02\) or \(20\) into \(11\), or reverses the conversion. We denote this operator by \(T_{p,j}\). Each digit gives the charge on one dimer.

We take the infinite-temperature trace over all particle numbers, \(\langle O\rangle=2^{-L}{\rm Tr}\,O\). The two sites of each dimer are independently occupied with probability \(1/2\), so the mean dimer charge is one and its variance is \(\chi_N=1/2\). Place a charge fluctuation \(Q=N_c-1\) at the central dimer \(c=\lfloor M/2\rfloor\), counting from zero. Its correlation with \(N_r(t)-1\), divided by \(\chi_N\), gives the signed charge profile at dimer \(r\). We measure the second moment of that profile in squared dimer spacings. Writing \(P=\sum_r(r-c)^2(N_r-1)\) gives

\begin{equation}
X(t)=\sum_r(r-c)^2\frac{\langle(N_r(t)-1)Q\rangle}{\chi_N}
    =\frac{\langle P(t)Q\rangle}{\chi_N}.
\end{equation}

Charge conservation gives the profile unit total weight. It starts on the source dimer, so \(X(0)=0\).

\subsection{Reference two-point force correlations}

Give a swap amplitude \(s\) and a pair conversion amplitude \(p\sigma_j\) on weak bond \(j\). The Hamiltonian for a sign pattern \(\sigma\) is

\begin{equation}
H_{\sigma}=H_{\rm ref}+s\sum_j T_{s,j}+p\sum_j\sigma_j T_{p,j}.
\end{equation}

The original chain has \(s=p=g\) and \(\sigma_j=1\). The phase probe \(H_\pi\) uses the same amplitudes with \(\sigma_j=(-1)^j\), so adjacent pair conversions acquire a relative sign of \(-1\) compared with two swaps (Fig.~\ref{fig:1}). Occupation-dependent tunneling phases have been measured relative to ordinary hopping in a fermionic Hubbard dimer \cite{ref-8}.

For real weights \(f_r\), write \(Q_f=\sum_r f_r(N_r-1)\). The force \(\dot Q_{f,\sigma}=i[H_\sigma,Q_f]\) is the rate at which weak hopping changes this weighted charge. To obtain the reference correlation for weights \(f,h\), form each force with the full hopping and use \(H_{\rm ref}\) to evolve it between insertions,

\begin{equation}
K^{\rm ref}_{fh,\sigma}(t)=
\langle e^{iH_{\rm ref}t}\dot Q_{f,\sigma}e^{-iH_{\rm ref}t}\dot Q_{h,\sigma}\rangle .
\end{equation}

During reference evolution each dimer retains its charge. For the product of forces to contribute to the trace, the second hop must restore the charges changed by the first. It must act on the same bond. Its two dimers have the same total charge at both insertions, so the two hops are either both swaps or both pair conversions. The latter contribute a squared sign \(\sigma_j^2=1\). The reference correlations therefore agree for every pair of profiles and at all times.

At fixed time these correlations determine the term quadratic in the weak hopping. Each force already supplies one hop, so the dynamics between the insertions at this order is generated by \(H_{\rm ref}\) (Appendix A). Paths involving different weak bonds can distinguish the signs at higher order.

\subsection{Orbital motion at fixed dimer charge}

The symmetric and antisymmetric one-particle orbitals of each dimer have energies \(+a\) and \(-a\). Averaging over their fast relative phase retains processes that conserve the total population imbalance between the orbitals. The resulting slow Hamiltonian contains the diagonal density energies and an exchange generated by the same intercell repulsion. Exchange can turn a symmetric orbital on one singly occupied dimer and an antisymmetric orbital on its neighbor into the opposite arrangement {[}Fig.~\ref{fig:1}(b){]}. It changes the internal states available to later hops while preserving both dimer charges. Appendix B derives this projection and describes a check with the leading Schrieffer--Wolff correction \cite{ref-9}.

\section{Methods for finite chains and the bulk current}

On each open chain we compare the two hopping signs at the same time in weak-hopping units, \(\tau=gt\). The spreading contrast is \(\Delta X(t)=X_+(t)-X_\pi(t)\), so a positive value means that the original sign spreads the charge farther. We average the normalized traces from all particle-number sectors, weighting each by its fraction of the full Hilbert space. We repeat the comparison in the orbital projection, varying the exchange while keeping the hopping and diagonal density energies fixed. Appendix B gives the trace construction.

On the infinite chain charge spreading is related to the total intercell current \(J_\sigma\), the sum of currents across the weak bonds. We use the continuity current of each Hamiltonian, including its hopping signs. Its autocorrelation per dimer is \(C_{J,\sigma}(t)=\lim_{M\to\infty}\langle J_\sigma(t)J_\sigma\rangle/M\). At equal time a bond carries squared current \(g^2\) on the two occupations that allow a hop, out of four equally probable occupations of its endpoint sites. Products of currents on distinct bonds have zero trace. This gives \(C_{J,\sigma}(0)=g^2/2\) for both signs. We write \(C_{J,\sigma}(t)/C_{J,\sigma}(0)=\int\cos(\omega t)\,d\mu_\sigma(\omega)\), where \(\mu_\sigma\) is the unit-mass intercell current spectrum.

The continuity equation gives \(X_\sigma''(t)=2C_{J,\sigma}(t)/\chi_N\) in the bulk \cite{ref-10,ref-11}. Since \(X_\sigma(0)=X_\sigma'(0)=0\), integration with an exponential time weight of inverse duration \(\eta>0\) relates the spreading to a filtered current response \(F_{\eta,\sigma}\),

\begin{equation}
F_{\eta,\sigma}=\int\frac{\eta^2}{\eta^2+\omega^2}\,d\mu_\sigma(\omega)
=\frac{\eta^3}{2g^2}\int_0^\infty e^{-\eta t}X_\sigma(t)\,dt .
\end{equation}

Thus \(F_{\eta,\sigma}\) is \(\eta^2/(2g^2)\) times the spreading averaged with the unit-area time weight \(\eta e^{-\eta t}\). We pair \(\eta=0.20\) at \(g=0.10\) with \(\eta=0.10\) at \(g=0.05\). In both cases the exponential falls as \(e^{-2\tau}\), so the comparison samples the same slow-time range. In frequency this Lorentzian samples the entire spectrum. To test whether the phase change also affects current at nonzero frequencies, we use a second weight that vanishes outside a finite frequency window. Fig.~\ref{fig:4}(b) gives the resulting bounds. Appendix C gives the infinite-chain bounds for both probes, and Appendix D compares frequency resolutions on finite rings.

\begin{figure*}[t]
\centering
\includegraphics[width=1\textwidth]{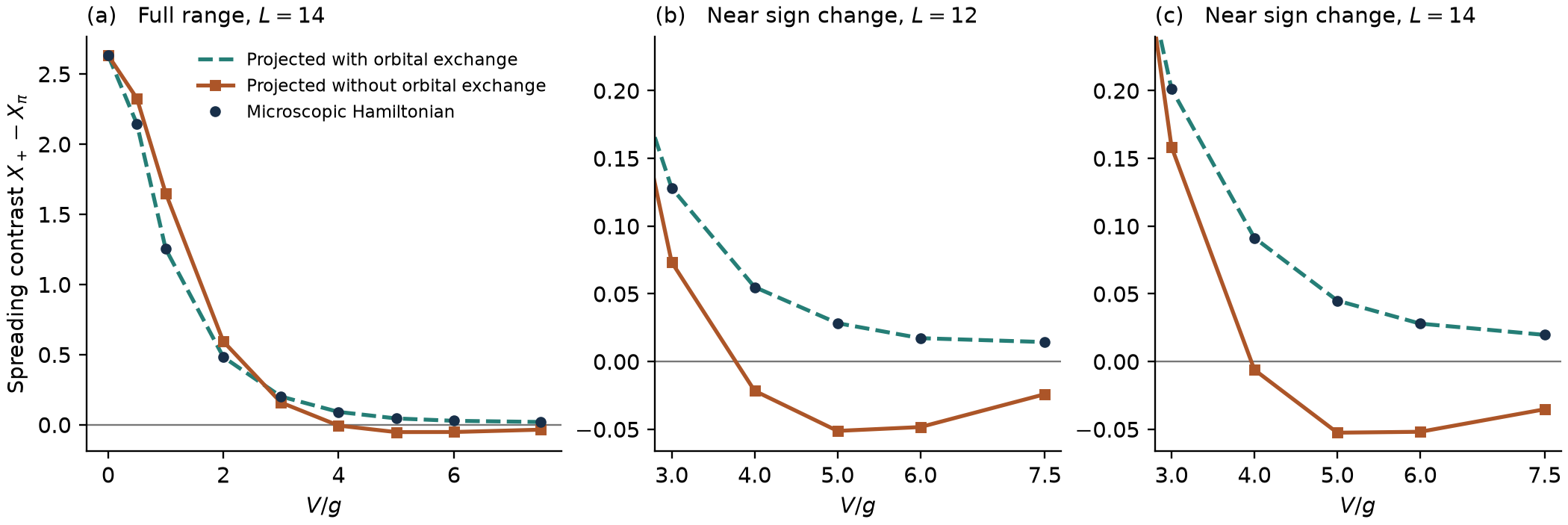}
\caption{Spreading contrast \(\Delta X=X_+-X_\pi\) at \(g=0.05\) and \(\tau=4\). Positive values mean greater spreading in the original chain. The two projections share the hopping and diagonal density terms. Panel (a) shows the full scan on fourteen sites. Panels (b) and (c) enlarge the region near the sign change on twelve and fourteen sites. Lines join sampled ratios.}\label{fig:2}
\end{figure*}

\section{Results and discussion}

\subsection{The energy cost of double occupancy weakens short-time interference}

In Fig.~\ref{fig:1}(a) both routes reach the same occupation state. The upper route has an amplitude proportional to \(p^2\sigma_j\sigma_{j+1}\) and the lower route one proportional to \(s^2\). At equal hopping magnitudes the two amplitudes add in the original chain and cancel in the phase probe at this order. Bao et al.~found a related cancellation in the extended Bose--Hubbard model, between direct pair hopping and a process in which the pair separates and reforms \cite{ref-12}. In our case each route consists of two single-fermion hops. We can change their relative phase while holding all hopping magnitudes fixed.

The two amplitudes first contribute to the same probability at order \(t^4\). For a source in the bulk, their contribution to the spreading contrast at this order is \(s^2p^2t^4/3\). At fixed hopping amplitudes, the first interaction correction to the contrast is \begin{equation}
\Delta X(V_{\rm in},V_{\rm out};t)-\Delta X(0,0;t)
=-\frac{s^2p^2V_{\rm in}^2}{45}\,t^6+O(t^8).
\end{equation}

The sign of this correction follows the energy difference between the two intermediate occupations. When both paths spend a time \(u\) in the intermediate state, the route that temporarily removes double occupancy acquires a relative phase of magnitude \(|V_{\rm in}u|\). Its initially constructive contribution is multiplied by \(\cos(V_{\rm in}u)\). The density interaction across a weak bond commutes with the weak hopping and drops out of the leading interaction correction. Appendix A derives the coefficient from the full thermal trace.

At longer times more hopping sequences contribute. Reversing the sign on alternate weak bonds changes the amplitudes of histories that make an odd number of pair conversions on those bonds. Histories with even counts retain their sign. The spreading contrast isolates the interference between these two groups, after averaging over initial states. Any prediction based solely on the common reference force correlations gives the same result for both sign patterns. It has an absolute error of at least \(|\Delta X|/2\) for one of the two chains.

\begin{figure*}[t]
\centering
\includegraphics[width=.89\textwidth]{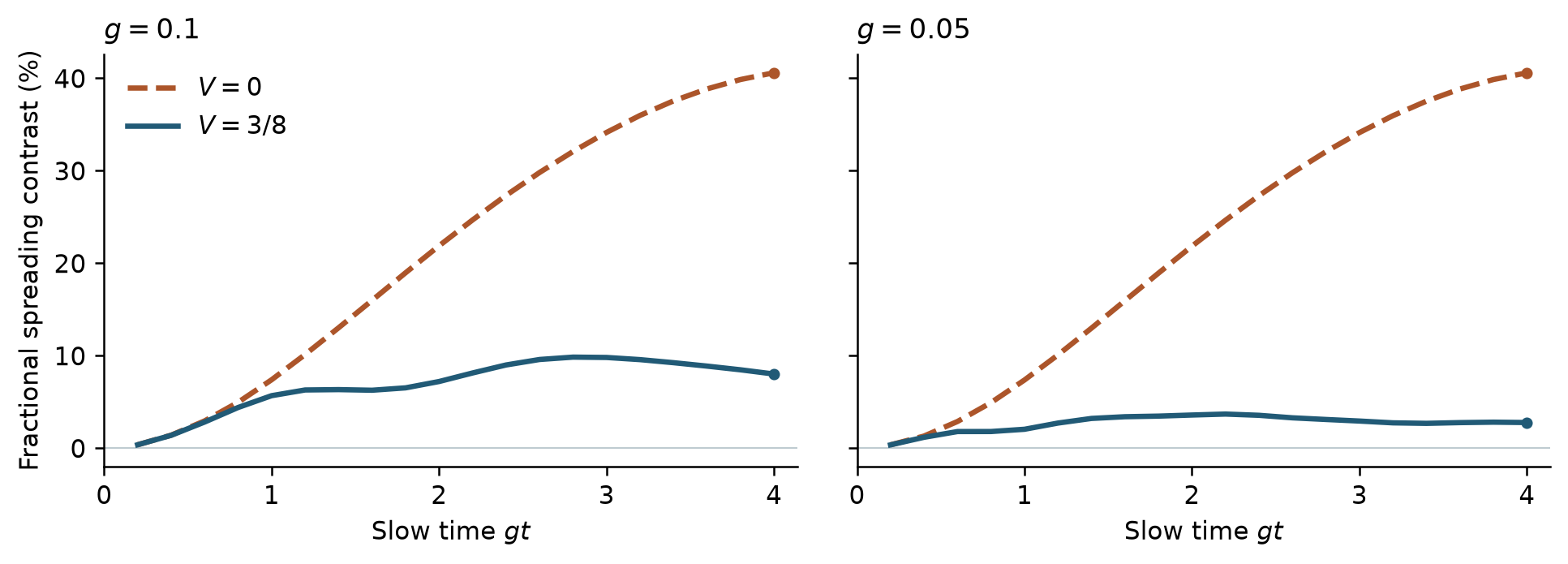}
\caption{Fractional spreading contrast \(\Delta X/X_+\) in fourteen-site open chains. The ratio is expressed as a percentage of the original-chain spreading and is evaluated at positive times. Dots mark \(\tau=4\). At each hopping the curves differ only in the density interaction.}\label{fig:3}
\end{figure*}

\begin{figure*}[t]
\centering
\includegraphics[width=.89\textwidth]{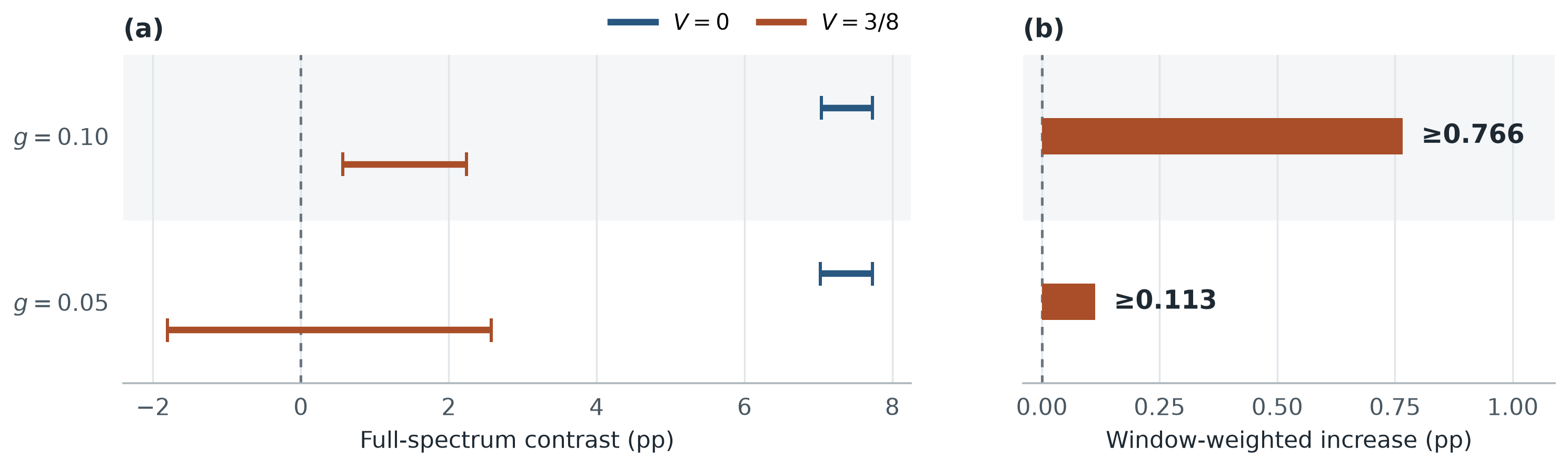}
\caption{Phase contrast in the infinite chain. (a) Capped lines give the bounds on the full-spectrum contrast \(F_{\eta,+}-F_{\eta,\pi}\) at matched resolution \(\eta/g=2\). Adding repulsion reduces its magnitude by at least 68.1\% at \(g=0.10\) and 63.3\% at \(g=0.05\). (b) Bars give the certified lower bounds on the increase in the response weighted by \(W\) on switching from the original chain to the phase probe at \(V=3/8\). The window \(0.02<|\omega|<1\) excludes zero frequency. The horizontal axes are in percentage points (pp) of total current weight.}\label{fig:4}
\end{figure*}

\subsection{Orbital exchange can determine the sign of the spreading contrast}

The intermediate occupations also differ in what the internal orbitals can do. Along the upper route, two neighboring singly occupied dimers can exchange opposite orbitals without transferring charge {[}Fig.~\ref{fig:1}(b){]}. The lower route has only one singly occupied dimer. This difference motivates an intervention in the projected Hamiltonian. We remove the orbital exchange term while keeping the hopping and both diagonal density terms fixed.

Fig.~\ref{fig:2} follows the spreading contrast at \(\tau=4\) on open chains of twelve and fourteen sites. We hold \(g=0.05\) fixed and vary \(V/g\) from zero to \(7.5\). Without orbital exchange the projected contrast crosses zero between \(V/g=3\) and \(4\) on both sizes. The full thermal trace and the projection with exchange give positive contrasts at every sampled ratio. At \(V/g=4\) on fourteen sites, restoring exchange changes the projected contrast from \(-0.00608\) to \(+0.09130\). The full trace gives \(+0.09083\).

The contrast also depends on the strength of the exchange term. At \(V/g=7.5\) on fourteen sites it is \(-0.03525\) with exchange removed and \(-0.01950\) at half strength. The exchange term at the strength derived from the microscopic Hamiltonian gives \(+0.01967\), close to the full thermal trace value of \(+0.01971\). Appendix B tests the accuracy of the orbital projection.

We can also track how adding repulsion changes the total phase effect in the microscopic chains. Fig.~\ref{fig:3} shows the fractional spreading contrast \(\Delta X/X_+\) before and after turning on \(V=3/8\). At \(\tau=4\) the fraction falls from 40.60\% to 8.01\% at \(g=0.10\) and from 40.59\% to 2.77\% at \(g=0.05\). At \(V=0\) the original chain is free and the probe still has occupation-dependent hopping.

\subsection{The intercell current distinguishes the signs on the infinite chain}

Continuity relates the bulk intercell current to the spread of the same charge fluctuation (Section III). We use the filtered current contrast \(\Delta F_\eta=F_{\eta,+}-F_{\eta,\pi}\) to compare the chains at the same resolution. It measures an exponentially weighted difference in spreading and has the same sign convention as \(\Delta X\). At \(\eta/g=2\), adding \(V=3/8\) reduces its magnitude by at least 68.1\% at \(g=0.10\) and 63.3\% at \(g=0.05\) {[}Fig.~\ref{fig:4}(a){]}. These lower bounds use the largest magnitude allowed for the interacting contrast and the smallest allowed for the control (Appendix C).

The full spectrum includes any current that persists indefinitely. To isolate the phase effect at nonzero frequency, we choose \(I=\{\omega:0.02<|\omega|<1\}\). This window lies below the free SSH interband threshold \(2(a-g)\) and excludes the zero-frequency peak. We apply the same nonnegative weight \(W(\omega)\) to both spectra and set it to zero outside \(I\). At \(V=3/8\) the weighted response \(\int_I W\,d\mu_\sigma\) increases on switching to the phase probe by at least \(0.766\) and \(0.113\) percentage points at \(g=0.10\) and \(0.05\), respectively {[}Fig.~\ref{fig:4}(b){]}.

\subsection{Scope and open questions}

A force correlation can describe how a hop and its return sample the reference dynamics. It can miss the relative phase of paths connecting the same occupations across several bonds. The comparison here gives a direct example: the two chains have identical reference force correlations and different thermal spreading. In Mori's projection formalism the exact memory contains evolution under a projected generator \cite{ref-13}. A weak coupling calculation can replace that evolution with reference dynamics \cite{ref-1}. Our result identifies the information lost when the description retains just those reference correlations.

The exchange intervention identifies a mechanism in finite chains at the times and couplings studied. Its role in the infinite chain remains open. At the weaker hopping the interacting interval in Fig.~\ref{fig:4}(a) includes zero. Fig.~\ref{fig:4}(b) gives a positive difference for the chosen frequency weight, while the difference in total weight over the same window remains undetermined. A separate bound for the original chain excludes at least 85\% of the free ballistic spreading coefficient at both hoppings (Appendix D). Local transitions in the reference dynamics already contribute spectral lines in this window (Appendix E). It remains to determine how much of the reduction in ballistic spreading is due to the identified paths and what law governs the eventual dc response.

This comparison suggests a way to test reduced descriptions of charge motion in other systems with internal states. Can a change in hopping phase leave the leading reference correlations fixed while redirecting a thermal charge fluctuation? The same question can be asked in larger units with several orbitals or in lattices with more than two routes between occupations. In the present chain, varying orbital exchange directly in the bulk would test whether the paths identified in finite chains mainly redistribute current at nonzero frequencies or also control its persistent part.

\section{Conclusions}

Two chains with the same reference force correlations can spread charge differently even after an infinite-temperature average. The energy of a doubly occupied intermediate state weakens the earliest interference contribution. Exchange of the internal orbitals can then decide which sign gives greater spreading. The phase distinction survives in the current spectrum of the infinite chain at nonzero frequencies, even as density repulsion reduces the filtered current contrast.

During the preparation of this work, the authors used large language models to assist with language editing of the manuscript and review of the computational code. After using this tool, the authors reviewed and edited the content as needed and take full responsibility for the content of the published article.

\section*{Data Availability}

The Zenodo dataset \emph{Data and code for phase-sensitive charge spreading in a strongly dimerized SSH chain} \cite{ref-14} contains the numerical results, certificates for the spectral bounds, and code for the calculations and data plots. Its DOI is \href{https://doi.org/10.5281/zenodo.24687870}{10.5281/zenodo.24687870}.

\appendix
\renewcommand{\thesubsection}{\thesection.\arabic{subsection}}
\section{The two-path contribution to the thermal trace}

\subsection{Reference response and finite-time interference}

To compare the weak-hopping expansions at fixed time, consider two dimer-charge profiles \(Q_f\) and \(Q_h\) as in Section II.B. Stationarity of the full thermal trace gives \(-\partial_t^2\langle Q_f(t)Q_h\rangle=\langle\dot Q_f(t)\dot Q_h\rangle\). The two signs give the same initial charge covariance. Its first derivative vanishes because \(Q_f\) and \(Q_h\) commute. Each force is linear in the weak hopping. When \(s\) and \(p\) scale together at fixed \(H_{\rm ref}\), the quadratic coefficient of the force correlation therefore uses reference evolution between its insertions. The equality of reference correlations fixes the same quadratic charge response for the two signs.

At finite hopping, group histories by the number of pair conversions on the bonds whose sign is reversed. The part common to both Hamiltonians is \(H_c=(H_++H_\pi)/2\) and the part that changes sign is \(T_f=(H_+-H_\pi)/2=p\sum_{j\ {\rm odd}}T_{p,j}\). The expansions of \(e^{-it(H_c\pm T_f)}\) about \(H_c\) converge for every finite time on a finite chain. Between occupation states \(x\) and \(y\), let \(E_{yx}\) and \(O_{yx}\) sum the amplitudes with even and odd numbers of \(T_f\) insertions in the original chain. The two full amplitudes are \(E_{yx}+O_{yx}\) and \(E_{yx}-O_{yx}\). Their squared magnitudes enter the charge second moment with weights \(P_y=\langle y|P|y\rangle\) and \(Q_x=\langle x|Q|x\rangle\) for the squared-distance readout and central source of Section II.A. Subtracting the two second moments gives

\begin{equation}
\Delta X(t)=\frac{4}{2^L\chi_N}\sum_{x,y}P_y Q_x\,\operatorname{Re}(E_{yx}^*O_{yx}).
\end{equation}

\subsection{Leading hopping paths and their interaction energies}

Expand \(P(t)\) in nested commutators with \(H_\sigma\). The coefficient of \(t^4\) is the trace of the fourfold commutator against \(Q\), divided by \(4!\chi_N\). The real hopping matrix and diagonal observables give an even series in physical time. Let \(N_{\rm dbl}=\sum_r n_{r,A}n_{r,B}\) count doubly occupied dimers. Conjugation of the full Hamiltonian by \((-1)^{N_{\rm dbl}}\) reverses \(p\) alone. The dimer charge rotation \((-1)^{\sum_r rN_r}\) reverses both \(s\) and \(p\). Both preserve \(P,Q\), so the response is even in each amplitude for any \(a,V,s,p\). With either hopping process absent the two sign patterns give the same charge profile. The first allowed mixed term, \(s^2p^2\), uses all four Hamiltonian factors in the fourth commutator. This excludes every power of \(a\) or \(V\) from that coefficient, at any interaction strength.

At this degree the part sensitive to relative signs fits on two adjacent weak bonds. Give their pair-conversion amplitudes independent values \(p_0,p_1\). The coefficient of \(s^2p_0p_1t^4\) in the normalized density correlation between source dimer \(i\) and target dimer \(j\) is the following matrix, obtained by the fourth commutator in the local trace over the \(2^6=64\) occupations of the six sites.

\begin{equation}
M_{ij}=\frac{1}{24}\begin{pmatrix}
-1&1&0\\
1&-2&1\\
0&1&-1
\end{pmatrix}.
\end{equation}

All three translations containing the source fit exactly when \(\min(c,M-1-c)\geq2\). Weighting their targets by displacement squared gives \(\sum_{ij}(j-i)^2M_{ij}=1/6\). The two repeated-bond contributions are each \(-1/24\) and retain their sign under the intervention. The mixed coefficients of \(s^2p^2t^4\) are consequently \(+1/12\) for the original chain and \(-1/4\) for the phase probe. The spreading contrast coefficient is \(1/3\). Exact finite-chain commutators for a central source give \(1/6,1/4,1/3,1/3\) on \(L=6,8,10,12\), respectively, at three different combinations of \(a,V,s,p\). The central sources at \(L=12,14,16\) all meet this support condition. Higher orders can reach the boundaries.

The staggered site transformation \(c_x\mapsto(-1)^x c_x\) takes \(H_\sigma(V_{\rm in},V_{\rm out})\) to \(-H_\sigma(-V_{\rm in},-V_{\rm out})\). Since the real density response is even in \(t\), it is invariant under simultaneous reversal of both couplings. Combined with the independent sign symmetries in \(s,p\), the first interaction-dependent terms in \(\Delta X\) require four weak hops and two density insertions. At degree six there is no strong hop in such a term. The weak-bond operator \(U_{\rm out}\) commutes with both diagonal densities \(P,Q\), with \(U_{\rm in}\), and with every weak hopping term, including its conditional projectors. It therefore drops out of the nested commutators for this coefficient. This excludes both \(V_{\rm in}V_{\rm out}\) and \(V_{\rm out}^2\). Strong intradimer hopping does not generally commute with \(U_{\rm out}\), so the selection rule applies to this order.

The four sign-sensitive weak hops have support on two adjacent weak bonds. Terms of \(U_{\rm in}\) outside their three dimers commute with the hops. The three possible source placements contribute \(-1/180,-1/90,-1/180\) in units of \(s^2p^2V_{\rm in}^2\) when the sixth nested commutator is traced with factor \(-1/(6!\chi_N)\). Their sum is \(-1/45\). Separate integer traces on ten and twelve sites reproduce the coefficient with both signs of the interdimer interaction and with unequal \(s,p\). For \(s=p=g\), let \(m_{n,\sigma}=\int\omega^n\,d\mu_\sigma(\omega)\) be the current moments. Twice integrating the cosine series for the current autocorrelation gives \(g^2m_{4,\sigma}/360\) as the \(t^6\) coefficient of \(X_\sigma\). Hence the interaction increases \(m_{4,\pi}-m_{4,+}\) by \(8g^2V_{\rm in}^2\). Dividing the spreading contrast by \(X_+=g^2t^2-g^2 m_{2,+}t^4/12+O(t^6)\) gives the interaction correction \(-g^2V_{\rm in}^2t^4/120+O(t^6)\) to \(\Delta X/X_+\) (Appendix C).

\section{Finite-chain propagation and accuracy of the orbital projection}

\subsection{Orbital projection and its first correction}

An individual dimer has two one-particle orbitals \(d_{r,\pm}=(c_{r,A}\pm c_{r,B})/\sqrt2\). Write \(n_{r,\pm}=d^\dagger_{r,\pm}d_{r,\pm}\) and \(B=\sum_r(n_{r,+}-n_{r,-})\). The orbital flip on a singly occupied dimer is \(S_r^+=d_{r,+}^\dagger d_{r,-}\) with \(S_r^-=(S_r^+)^\dagger\). The strong hopping is \(aB\). Group the remaining terms as \(H-aB=\sum_m W_m\), with \([B,W_m]=mW_m\). Averaging over the fast intradimer oscillation selects \(W_0\), which preserves \(B\). This projection retains both orbitals and every sector of \(B\). The projector \(\Pi_r\) onto \(N_r+N_{r+1}=2\) commutes with \(B\) and with hopping on that bond. It factors out of the projection onto \(m=0\), giving the leading projected Hamiltonian for each sign pattern.

\begin{equation}
\begin{aligned}
W_{0,\sigma}={}&V_{\rm in}\sum_r n_{r,+}n_{r,-}
 +\frac{V_{\rm out}}4\sum_r N_rN_{r+1}\\
&-\frac{V_{\rm out}}4\sum_r(S_r^+S_{r+1}^-+\mathrm{h.c.})\\
&+\frac12\sum_r [s(1-\Pi_r)+p\sigma_r\Pi_r]\\
&\qquad{}\times\big(d_{r,+}^\dagger d_{r+1,+}
                  -d_{r,-}^\dagger d_{r+1,-}+\mathrm{h.c.}\big).
\end{aligned}
\end{equation}

The edge occupations on an intercell bond are \(n_{r,B}=(N_r-S_r^+-S_r^-)/2\) and \(n_{r+1,A}=(N_{r+1}+S_{r+1}^++S_{r+1}^-)/2\). In their product, averaging over the fast rotation retains the density term with coefficient \(V_{\rm out}/4\) and the oppositely directed orbital flips with coefficient \(-V_{\rm out}/4\). The latter exchange the internal states of neighboring singly occupied dimers. Both charges stay fixed during that step, but subsequent hops act on the exchanged states. The factor in square brackets is \(g\) in the original chain and changes sign on charge-two sectors of odd bonds in the phase probe. Since \(P,Q\) commute with \(B\), \(aB\) drops out of their leading correlation.

A Schrieffer--Wolff rotation gives the first correction from virtual transitions between sectors of different orbital imbalance \cite{ref-9}. The research dataset gives its derivation, the corresponding transformation of the source and readout, and a check in which the strong hopping is varied independently.

\subsection{Thermal traces and projection errors}

For each open chain we diagonalize all particle-number sectors and sum the traces with their infinite-temperature weights. Reflection splits the microscopic Hamiltonian into smaller blocks, together with the double-occupancy parity rotation when needed for the phase probe. When reflection moves the source dimer we keep the matrix elements of \(P\) and \(Q\) between opposite reflection sectors, including both conjugate contributions. The projected calculation also resolves the conserved orbital imbalance \(B\). We check the results against unreduced traces and independent propagators.

Direct projection of the microscopic Hamiltonian in the eight-site orbital basis reproduces this local expression to floating-point precision. To isolate the role of orbital exchange, we keep both diagonal density terms and the projected hopping fixed while varying the exchange strength (Section IV.B). The complementary control retains exchange and removes both diagonal density terms.

On sixteen sites at \(g=0.1\) and \(\tau=4\) the complete-trace spreading contrast is \(0.13323\). A model with only the common reference force correlations assigns both signs the same prediction. Its error in at least one branch is therefore at least half the contrast, or \(0.06661\) squared dimer spacings. At both hoppings on sixteen sites, the root-mean-square deviation of the projected contrast from the full contrast is about 1.1\% of the root-mean-square full contrast. Both averages use the same 13 times, \(\tau=1.6,1.8,\ldots,4\).

An error common to both signs could cancel in their difference. We therefore also compare the original-chain spreading itself. At \(L=12\), \(g=0.1\) and \(\tau=4\), keeping only the charge swaps gives a second moment of \(0.95383\). The full Hamiltonian gives \(1.17561\), and the leading orbital projection gives \(1.17225\). On sixteen sites the first correction to the Hamiltonian with the original density operators increases the root-mean-square error in this spreading at \(g=0.1\) and decreases it at \(g=0.05\).

As an independent check at \(L=16\), we propagate a full and an empty source dimer with the same random-phase environment \cite{ref-15}. Their respective weights are \(+1/2\) and \(-1/2\) in the normalized trace, while both singly occupied source states have \(Q=0\). Hence half the difference estimates \(X(t)\) without bias. Using each environment for both signs and for both the full and the projected dynamics retains the covariance of the four traces. The sampled contrasts at the weaker hopping vary between batches. The quoted finite-chain results use complete traces.

\section{Spectral moments and bounds from local current operators}

\subsection{Current normalization and spectral moments}

In each full Hamiltonian, \(J_\sigma\) is the sum of the currents that cross the weak bonds. For the original chain the current across bond \(r\) is \(ig(c^\dagger_{r,B}c_{r+1,A}-\mathrm{h.c.})\). The phase probe multiplies the current by the same occupation-dependent signs as the corresponding hops. At \(s=p=g\) the squared bond current equals \(g^2\) when exactly one of the two connected sites is occupied and is zero otherwise. This occurs with probability \(1/2\) in the infinite-temperature trace. Different bonds have zero equal-time cross trace. Hence the intercell current autocorrelation per dimer satisfies \(C_{J,\sigma}(0)=g^2/2\) in both chains. For the phase probe, translation by one dimer followed by the rotation \((-1)^{N_{\rm dbl}}\) preserves the Hamiltonian and translates each density and its current. Thus the bulk continuity relation \(X_\sigma''(t)=2C_{J,\sigma}(t)/\chi_N\) applies to a fixed source dimer in both chains.

The curvature of the normalized current autocorrelation at the origin is \(-m_{2,\sigma}\). The continuity relation then gives \(-g^2m_{2,\sigma}/12\) for the \(t^4\) coefficient in \(X_\sigma\). Its difference between the two signs, evaluated from the charge trace in Appendix A, gives

\begin{equation}
m_{2,\pi}-m_{2,+}=4g^2.
\end{equation}

For general real \(s,p\), the equal-time variance is \((s^2+p^2)/4\) and the unnormalized second-moment shift is \(2s^2p^2\). Direct evaluation at equal amplitudes gives \(m_{2,+}=2a^2+4g^2+V^2/2\) and \(m_{2,\pi}=2a^2+8g^2+V^2/2\) for uniform \(V\). The additional term comes from oppositely directed hops on neighboring weak bonds. A second moment integrates over all frequencies. Locating changes within a frequency window requires a separate bound.

For \(s=p=g\ne0\), write \(\widehat J_\sigma=J_\sigma/g\). In the infinite-temperature trace norm per dimer, the second moment is \(m_{2,\sigma}=\|[H_\sigma,\widehat J_\sigma]\|^2/\|\widehat J_\sigma\|^2\). Consider two adjacent weak bonds on which both hops are allowed. On the odd bond the phase probe multiplies the active hop by \((-1)^{n_{j,A}+n_{j+1,B}}\), the parity of the two spectator sites. A hop on the neighboring bond flips one spectator. The two orders of the weak hops therefore have equal amplitudes under \(H_+\) and opposite amplitudes under \(H_\pi\). If \(d_j=\pm1\) denotes the directed displacement, the crossed commutator of hopping and current on these bonds has matrix element of magnitude \(|d_{j+1}-d_j|\) times the absolute difference of the two unit amplitudes. It is nonzero only for opposite displacements under \(H_\pi\), where its magnitude is four. Two of the sixteen occupations of the four hopping sites allow such a pair. Hence each adjacent pair adds \(4^2(2/16)=2\) to the unit-amplitude squared commutator norm. Different bond pairs flip different sets of sites and are orthogonal in the trace.

The other three contributions can be counted on a single weak bond. The commutator of a hop with its own directed current is diagonal and has squared norm two per dimer. Commutation with the strong hopping moves a particle between next-nearest sites in two possible ways, each of squared norm \(1/2\). Only the intracell density interaction multiplies an active weak hop by the occupation difference between its two spectator sites. Both an active hop and unequal spectator occupations are required, giving squared norm \(1/4\). A single sign-reversed bond term is conjugate to the original bond term by \((-1)^{N_{\rm dbl}}\), which commutes with the strong hopping and interaction. These contributions have the same norm for both signs. Diagonal terms, next-nearest hops, single weak hops and double hops have distinct changes of site occupations and are mutually orthogonal. The squared norm per dimer with independent interactions is therefore \(a^2+V_{\rm in}^2/4+2g^2\) for \([H_+,\widehat J_+]\), with an additional \(2g^2\) for the phase probe. Dividing by \(\|\widehat J\|^2=1/2\) gives the two moment formulas above.

Each local commutator spans at most three adjacent dimers. Disjoint commutators have zero inner product, while two overlapping supports span at most five dimers. A periodic ring of six dimers suffices for the bulk norm per dimer when the closing bond carries the fermionic sign. Finite-ring traces with this boundary sign reproduce the moment polynomial, including checks with unequal swap and pair-conversion amplitudes.

For the original chain at \(V=0\), write \(E(k)e^{i\phi(k)}=a+ge^{ik}\), and let an overbar denote the Brillouin-zone average. With the two dimer orbitals equally weighted in the infinite-temperature trace, Parseval's identity for the Bloch propagator gives

\begin{equation}
X_+(t)=t^2\overline{(E')^2}+
       \overline{(\phi')^2\sin^2(Et)} .
\end{equation}

Here primes denote \(k\) derivatives. For \(0<g<a\), averaging \(a^2g^2\sin^2k/E(k)^2\) gives \(\overline{(E')^2}=g^2/2\). The second term is bounded by \(\overline{(\phi')^2}=g^2/[2(a^2-g^2)]\). Differentiating twice leaves a constant and oscillations at \(2E(k)\), which gives the zero-frequency atom and the interband threshold of the free-chain intercell current spectrum in Section IV.C.

\subsection{Variational bounds at finite resolution}

Local operator optimization has previously been used to identify slowly evolving operators in spin chains \cite{ref-16}. Here we use local trial operators to bound the intercell current response directly in the infinite chain. Use the real trace inner product per dimer on Hermitian operators and set \(j=J_\sigma/\|J_\sigma\|\) and \(d=i[H_\sigma,\cdot]\). The generator \(d\) is skew-adjoint. For a fixed sign, suppress the index \(\sigma\) in \(C_J\), \(F_\eta\) and \(\mu\). At resolution \(\eta>0\) the Abel-regularized transport coefficient in squared dimer spacings per unit time is

\begin{equation}
\begin{aligned}
D_\eta&=\frac{g^2}{\eta}F_\eta
       =\frac1{\chi_N}\int_0^\infty e^{-\eta t}C_J(t)\,dt\\
      &=g^2\eta\,\big(j,(\eta^2+d^\dagger d)^{-1}j\big).
\end{aligned}
\end{equation}

For any local trial sums \(u,v\), completion of squares gives

\begin{equation}
2(j,u)-\eta^2\|u\|^2-\|du\|^2
\ \leq\ \frac{D_\eta}{g^2\eta}\ \leq\
\frac{\|j-dv\|^2+\eta^2\|v\|^2}{\eta^2}.
\end{equation}

The unrestricted maximum on the left and minimum on the right coincide by skew-adjointness. The normalized zero-frequency mass \(f_{\rm B}=\mu(\{0\})\) also satisfies \(f_{\rm B}\leq \|j-dv\|^2\). For the local calculation let \(X,Y,Z\) denote Pauli matrices acting on the empty and occupied states of one site. Products such as \(XX\) mean a tensor product on consecutive physical sites. The hopping terms have coefficients \(a/2\) or \(g/2\) multiplying \(XX+YY\). Centering the density interaction leaves \((V/4)ZZ\) on each bond up to a constant and a multiple of conserved total charge, both of which leave the current correlation unchanged.

Each trial operator is a sum of translates of a product of Pauli matrices. Distinct normalized string sums are orthogonal in the trace. For the phase probe, every sign-reversed bond carries an extra \(Z\) on each of the two spectator sites in both hopping and current. We therefore sum over translations of the four-site period. All strings generated by commutation enter the residual, including those longer than the trial support. Choosing rational coefficients for the trials permits exact integer evaluation of the squared norms.

The Lorentzian weight \(k_\eta(\omega)=\eta^2/(\eta^2+\omega^2)\) samples the entire current spectrum, including zero frequency. At \(V=0\), the original SSH chain has half its normalized current weight at zero and half in \(2(a-g)\leq|\omega|\leq2(a+g)=4\). Thus \(F_{\eta,+}(0)\) lies between \((1+k_\eta(4))/2\) and \((1+k_\eta(2(a-g)))/2\). For the phase probe we use variational bounds also at \(V=0\). Subtract the two response intervals before rounding to obtain the filtered current contrast \(\Delta F_\eta=F_{\eta,+}-F_{\eta,\pi}\), in the same order as Fig.~\ref{fig:4}(a). If the control interval has positive lower endpoint \(l_0\) at \(V=0\) and the interacting interval is \([l_1,u_1]\), then \begin{equation}
1-\frac{|\Delta F_\eta(3/8)|}{|\Delta F_\eta(0)|}\ \geq\
1-\frac{\max(|l_1|,|u_1|)}{l_0}.
\end{equation} At the matched resolution \(\eta=2g\) the exact interval endpoints give Fig.~\ref{fig:4}(a).

At fixed absolute width \(\eta=0.1\), the same inequality still gives reductions of at least 61.0\% at \(g=0.1\) and 63.3\% at \(g=0.05\). Both reductions compare the contrast magnitude with its value at \(V=0\) at the same hopping and resolution.

The difference of Lorentzian weights \(k_1-k_{0.4}\) also verifies that phase reversal changes the nonzero-frequency spectrum. This weight vanishes at the origin, and the change in its integral is strictly positive at both tested hoppings with \(V=3/8\). Fig.~\ref{fig:4}(b) localizes this test to an interval strictly inside the free-chain gap.

\subsection{Spectral weight inside the free-chain gap}

For the original chain \(\int k_\eta\,d\mu_+=\eta D_\eta/g^2\). The function \(b_*(\omega)=k_{0.2}(\omega)-k_{0.1}(\omega)\) has maximum \(1/3\) at \(|\omega|=\sqrt{0.02}\). We choose an upper edge of one mean hopping, below the interband threshold of the free-chain intercell current at both hoppings. The filter takes equal values at frequencies whose product is \(0.2\times0.1\), which fixes the lower edge at \(0.02\). Outside the open window \(I=\{\omega:0.02<|\omega|<1\}\) its maximum is \(h=b_*(0.02)=b_*(1)=75/2626\). Bounding the filter by \(1/3\) inside and by \(h\) outside gives

\begin{equation}
\mu_+(I)\ \geq\
\frac{(0.2D_{0.2}-0.1D_{0.1})/g^2-h}{1/3-h}.
\end{equation}

Inserting the certified lower bound for \(D_{0.2}\) and upper bound for \(D_{0.1}\) gives the minimum total weight \(\mu_+(I)\) in Table~\ref{tab:I}.

Construct rational functions \(q_\sigma(x)=c_\sigma+\sum_\eta a_{\sigma,\eta}\eta^2/(\eta^2+x)\), with \(x=\omega^2\). Evaluated at \(x=\omega^2\), both are nonpositive outside \(I\), including at its endpoints. The chosen rational coefficients give \(q_\pi+q_+\leq0\) and \(0\leq-q_+\leq 0.0182\) throughout \(I\). Then positivity of the measures gives \begin{equation}
\int q_+\,d\mu_+ + \int q_\pi\,d\mu_\pi
\leq \int_I (-q_+)(d\mu_\pi-d\mu_+).
\end{equation} The fixed weight \(W=-\mathbf{1}_I q_+/0.0182\) is between zero and one. As \(W\) varies inside \(I\), a redistribution within the window can change the weighted response even at fixed total window weight. For each hopping, construct rational minorants \(u_\pi\leq W\) and \(u_+\leq-W\) on the full frequency axis. Positivity gives \begin{equation}
\int_I W(d\mu_\pi-d\mu_+) \geq \int u_\pi\,d\mu_\pi+\int u_+\,d\mu_+ .
\end{equation} Each term on the right is bounded using the filtered current responses and the sign of its coefficient. This yields Fig.~\ref{fig:4}(b) with the same \(W\) at both hoppings. The inequalities on the full frequency axis are verified by exact polynomial sign tests.

The weighted changes can also be checked without density interactions. At \(V=0\) the original chain has no current spectral weight in \(I\) and the window-mass inequality gives \(\mu_\pi(I)\geq 8.37\%\) and \(5.49\%\) at \(g=0.10\) and \(0.05\), respectively. The positive lower bound on \(W\) throughout the open window implies a strictly positive weighted spectral difference in this control.

\section{Persistent current and frequency resolution}

\subsection{Ballistic spreading in the original chain}

For the original chain the spatial second moment measures the persistent component of its intercell current. Integrating the continuity relation twice gives

\begin{equation}
\begin{aligned}
\frac{X_+(t)}{g^2t^2}&=\int {\rm sinc}^2(\omega t/2)\,d\mu_+(\omega)\\
&\longrightarrow \mu_+(\{0\})\equiv f_{\rm B},\\
{\rm sinc}(x)&=\frac{\sin x}{x}.
\end{aligned}
\end{equation}

At each nonzero frequency the kernel tends to zero as \(t\to\infty\) and it equals one at zero. Bounded convergence therefore leaves exactly the zero-frequency mass. The normalized ballistic weight \(f_{\rm B}\) gives the ballistic spreading coefficient \(g^2 f_{\rm B}\) multiplying \(t^2\) in the bulk charge second moment. All spectral fractions and moments below refer to this intercell current. Assigning separate physical coordinates to sites \(A,B\) within the cell adds the time derivative of an intracell polarization to the current, in the same length units. Its zero-frequency projection vanishes. The unnormalized persistent weight is consequently invariant under this change, while the equal-time variance, normalized spectral fractions and finite-frequency moments can change.

In the original SSH chain at \(V=0\) and the same \(a,g\), exactly half of the intercell current weight is at zero frequency. All remaining weight comes from transitions between the two orbital bands with \(|\omega|\geq 2(a-g)\). This threshold is 3.6 at \(g=0.1\) and 3.8 at \(g=0.05\). The interval \(0.02<|\omega|<1\) therefore contains neither the free ballistic atom nor any free interband absorption.

Current overlap with conserved operators yields lower bounds on persistent current in one-dimensional quantum systems \cite{ref-17}. We need an upper bound for the original interacting chain. Let \(\Pi_0\) project an operator onto its zero-frequency component. With \(dA=i[H_+,A]\), one has \(\Pi_0 dA=0\). Any trial polarization \(A\) gives \(f_{\rm B}\leq\|J-dA\|^2/\|J\|^2\). We translate trial strings supported on at most ten physical sites through the infinite chain. Their commutator norms include every generated string, including longer ones. A second pair of variational inequalities uses strings supported on at most nine sites to bound the average of a filter \(b_*(\omega)\) that vanishes at zero. Integer evaluation of these local norms certifies both results.

\begin{table*}[t]
\centering
\caption{Infinite-chain bounds on the normalized ballistic weight \(f_{\rm B}\) and the total current spectral weight \(\mu_+(I)\) in the original SSH chain at \(V=3/8\), with the exact free-chain values at either hopping. The frequency interval includes both signs and excludes its endpoints. Upper bounds are rounded up and lower bounds down.}\label{tab:I}
\begin{tabular}{lrrr}
\toprule
Fraction of current spectral weight & Free chain & \(g=0.1\), interacting & \(g=0.05\), interacting \\
\midrule
At \(\omega=0\) & \(50\%\) & \(\leq 7.344\%\) & \(\leq 4.749\%\) \\
In \(0.02<\lvert\omega\rvert<1\) & \(0\) & \(\geq 17.33\%\) & \(\geq 19.12\%\) \\
\bottomrule
\end{tabular}
\end{table*}

The equal-time current variance is independent of \(V\) at fixed \(g\). Relative to the exact free-chain coefficient \(g^2/2\), Table~\ref{tab:I} therefore implies reductions of at least 85.31\% and 90.50\% in \(g^2f_{\rm B}\) for \(g=0.10\) and 0.05, respectively. The window-mass bound allows either discrete lines or a continuum.

\subsection{Finite sizes and observation times}

At \(g=0.10\) increasing the periodic chain length from 16 to 18 sites changes the broad-resolution response \(D_{0.1}\) from \(0.016312\) to \(0.016279\). At the same sizes the narrow-resolution response \(D_{0.00625}\) changes from \(0.028272\) to \(0.021607\). Both calculations trace over all particle numbers and retain the fermionic sign on the closing bond. Agreement at the broader resolution gives little control over the narrow-resolution result \cite{ref-18}.

An independent real-space check leads to a similar caution about time windows. On a 48-site open chain at \(g=0.1\), \(V=3/8\), the original-chain spreading gives an apparent exponent \(\log_2[X_+(40)/X_+(20)]=1.023\). Yet the secant rates \([X_+(t_2)-X_+(t_1)]/[2(t_2-t_1)]\) over \(t=20\)--30 and 30--40 have a later-minus-earlier difference of \(-0.00329\), with a 95\% sampling interval \([-0.00572,-0.00082]\). The estimate pairs successive bond dimensions using multilevel sampling \cite{ref-19}. A nearly linear second moment on this window can coexist with a changing effective rate.

At \(g=0.1\), \(V=3/8\), the fractional spreading contrasts at \(\tau=1\) are 5.52\%, 5.68\% and 5.68\% on \(L=12,14,16\). By \(\tau=4\) the same fractions are 5.58\%, 8.01\% and 9.45\%. This size dependence at the endpoint motivates the separate infinite-chain comparison in Fig.~\ref{fig:4}. At \(g=0.1\), \(\eta=0.4\), the sixteen-site periodic trace gives \(\Delta F_\eta=+0.0113371\), within \(0.00070\) of the infinite-chain result using the unrounded variational bounds in Appendix C.

\section{Intercell current correlations under reference dynamics}

We evaluate the intercell current operator of the original SSH chain under the reference Hamiltonian. Every dimer charge is conserved during this evolution, yet the current operator connects reference eigenstates with energy differences in the window \(I\) of Table~\ref{tab:I}. To see their origin, take a weak bond whose two endpoint dimers share a single particle. A full outside dimer on one side and an empty one on the other isolate the two endpoints. With the particle next to the full neighbor the two-site Hamiltonian is \(a\sigma_x+V n_{\rm edge}\), where \(\sigma_x\) exchanges the two one-particle site states and \(n_{\rm edge}\) projects onto the site next to the full dimer. The two orbital energies are \(V/2\pm\sqrt{a^2+V^2/4}\). Next to the empty neighbor its levels are \(\pm a\). The bond-current operator transfers the particle between these environments. Subtracting energies on the same branch gives \(|V/2\pm(\sqrt{a^2+V^2/4}-a)|\), or \(0.17827\) and \(0.19673\) at \(g=0.1\), \(a=1.9\), \(V=3/8\).

For the bond current in units of \(g\) the sum of the squared matrix elements over both branches and both directions is one. Each of the four dimers has four equally weighted occupations, giving a trace factor \(4^{-4}\). Dividing by the equal-time variance \(1/2\) gives \(1/128\) of the normalized reference current spectral weight for this choice of outside dimers. Mirror reflection and particle--hole conjugation give four disjoint contributions, hence at least \(1/32\) in the window. The selection rule in Section II.B removes cross terms between different bonds. Each surviving pair-conversion sign enters squared, so the same reference current spectrum is obtained with the current operator of the phase probe.

For a fuller count, let \(l,r\) be the lengths of the singly occupied runs outside the two probed dimers. Each dimer is independently singly occupied with probability \(1/2\), so the probability of \(l+r=n\) is \((n+1)/2^{n+2}\). Enumerating through \(l+r=6\) accounts for \(247/256\) of the variance. Assigning the entire unenumerated weight to either side of the window places the fraction between about 41.77\% and 45.29\% at both hoppings. The retained line positions use floating-point energies. The remaining probability \(9/256\) bounds the omitted spectral weight exactly. These local transitions give a nonzero reference spectrum even though each dimer charge is conserved under the reference Hamiltonian.

\section*{References}
\renewcommand{\bibfont}{\footnotesize\linespread{0.95}\selectfont}
\bibliography{references}

\end{document}